\documentclass[letterpaper, 10pt, conference]{IEEEtran}

\usepackage[
  letterpaper,       % Force le format US Letter (8.5 x 11 inches)
  top=72pt,          % Marge supérieure de 72 pt (1 inch)
  bottom=54pt,       % Marge inférieure de 54 pt (0.75 inch)
  left=54pt,         % Marge gauche de 54 pt (0.75 inch)
  right=54pt,        % Marge droite de 54 pt (0.75 inch)
  marginparwidth=0pt,
  marginparsep=0pt
]{geometry}

\usepackage{amsmath,amssymb,amsfonts}   % maths
\usepackage{graphicx}                   % \includegraphics
\usepackage{booktabs}                   % nicer tables
\usepackage{algorithm}                  % floating algorithm environment
\usepackage{algorithmic}                % pseudo-code body (IEEE flavour)
\usepackage{cite}                       % compresses [1], [2], [3] -> [1]-[3]
\usepackage{url}
\usepackage{tikz}
\usetikzlibrary{positioning,arrows.meta,calc}
\usepackage[hidelinks,pdftex,
	pdftitle={Affordance-Based Landing on a Moving Platform Using Optic Flow},
	pdfauthor={F. Farah Affonso Alves, N. Salvage, A. H. P. Morice, G. Bouchet, F. Bateman, J. R. Serres}]{hyperref}
\graphicspath{{./}{images/}{../images/}}

\newtheorem{theorem}{Theorem}
\newtheorem{proposition}[theorem]{Proposition}
\newtheorem{corollary}{Corollary}   % own counter: no Theorem precedes it
\newtheorem{definition}{Definition}
\newtheorem{assumption}{Assumption}
\newtheorem{remark}{Remark}

\newenvironment{proof}[1][Proof]{\noindent\textit{#1.}\ }{\hfill$\blacksquare$\par\vspace{2mm}}

\title{\LARGE \bf
	Affordance-Based Landing on a Moving Platform Using Optic Flow}

\author{Felipe Farah Affonso Alves$^{1,2}$, Nicolas Salvage$^{2}$, Antoine H.P. Morice$^{2}$, Gilles Bouchet$^{3}$, \\François Bateman$^{4}$, Julien R. Serres$^{2,5}$
	\thanks{This work was supported by Aix Marseille University and the Centre National de la Recherche Scientifique - CNRS Institutes (Biology, Informatics, \& Engineering). Development repository (private): \url{https://github.com/Berffe/OdometryMaxxing}}%
	\thanks{$^{1}$ENPC, Institut Polytechnique de Paris, Marne-la-Vallée, France
		{\tt\small felipe.farah-affonso-alves@enpc.fr}}%
	\thanks{$^{2}$Aix Marseille Univ, CNRS, ISM, Marseille, France}%
	\thanks{$^{3}$Aix Marseille Univ, CNRS, IUSTI, Marseille, France}%
	\thanks{$^{4}$\'Ecole de l'Air et de l'Espace, Salon-de-Provence, France}%
	\thanks{$^{5}$Institut Universitaire de France, IUF, Paris, France
		{\tt\small julien.serres@univ-amu.fr}}%
}

\begin{document}
	
	\maketitle
	\thispagestyle{empty}   % ECC papers carry no page numbers at all:
	\pagestyle{empty}       % these two lines remove them everywhere.
	
	%%=========================================================================
	\begin{abstract}
		Landing an Unmanned Aerial Vehicle (UAV) on a moving platform using monocular vision requires not only controlling the descent, but also determining whether the observed platform motion can be safely followed by the vehicle. This study introduces an affordance-based landing strategy using optic flow as the primary source of environmental information, called BeeDeckLander. Stability limits and disturbance-rejection requirements are combined into a height-dependent admissible gain region, including a lateral stability bound accounting for non-zero commanded divergence. Its non-emptiness at landing-gear height provides a terminal feasibility criterion, complemented by a height-free visual-mismatch condition on vehicle–platform synchronization. BeeDeckLander evaluates both conditions online during a probing phase before committing to descent, then schedules its gains within the estimated region. Over 144 simulated runs, the gate selectively rejects conditions associated with larger and more dispersed touchdown velocities than when the same maneuvers are flown without it.
	\end{abstract}	
	%%=========================================================================

	%%=========================================================================
	%%  INTRODUCTION -- revised for ieeeconf (ECC 2027)
	%%=========================================================================
	\section{INTRODUCTION}
	
\begin{figure}[!ht]
		\centering
		\includegraphics[width=0.8\columnwidth]{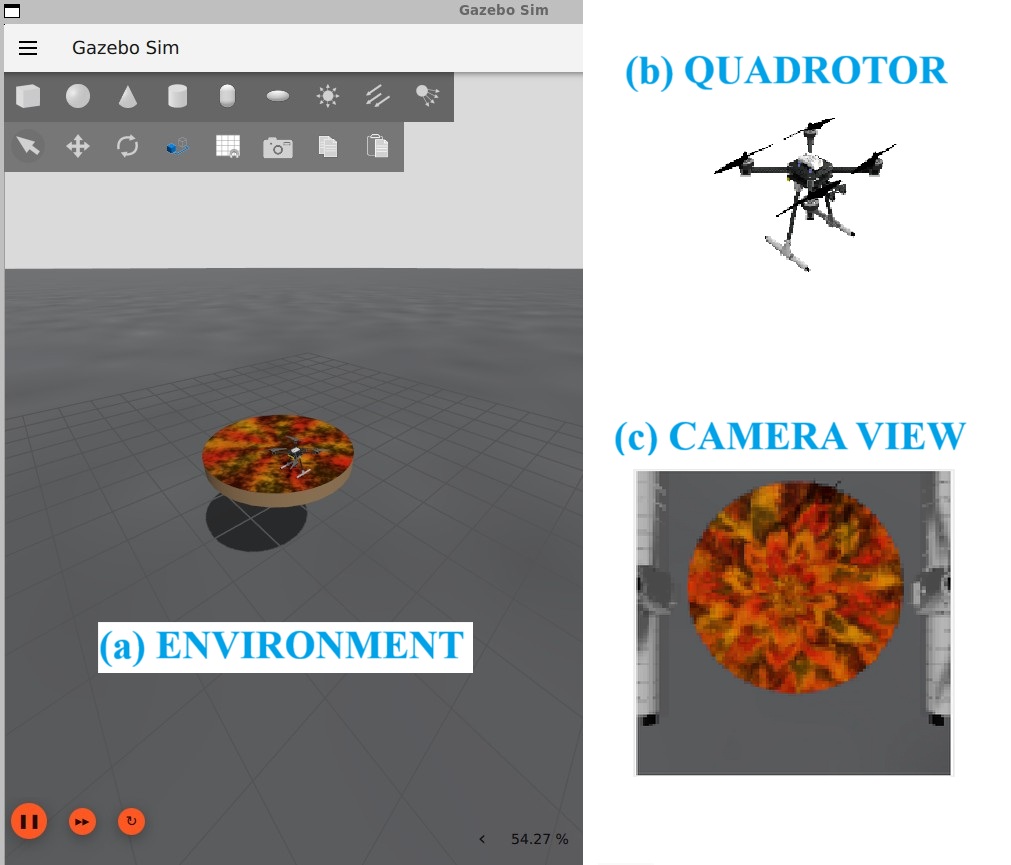}
		\caption{(a) Simulated Gazebo environment. (b) the quadrotor with its downward-looking camera. (c) the camera view of the moving platform.}
		\label{fig:setup}
	\end{figure}

	Landing safely on a moving platform remains an open problem for unmanned aerial
	vehicles (UAVs), and recurs in fields spanning from offshore to terrestrial vehicle
	operations (Fig.~\ref{fig:setup}). Bees, on the other hand, land on rapidly oscillating flowers while
	relying mostly on the apparent motion of objects in their visual field, that
	is, on optic flow~\cite{srinivasan2000grazing, baird2013universal}. For robotic
	applications, the appeal is a reduction in weight and complexity, since a single
	monocular camera can serve as the main source of measurements. This matters
	most for the vehicles least able to carry alternatives: small rotorcraft whose
	payload and power budgets exclude the lidar and beacon-based solutions that
	dominate the shipboard landing literature~\cite{abujoub2018landing}.
	
	From a downward-looking camera the observables are the ventral optic flow
	($\omega_x$, $\omega_y$) and the flow divergence ($\omega_z$): information along
	all three axes of motion, but normalized by the same relative height. Holding
	$\omega_z$ constant produces an exponential descent in which height and
	velocity vanish together, although bumblebees schedule their approach in
	discrete phases instead~\cite{goyal2022bumblebees,
		devries2025follow}. Landing systems regulating these variables have been
	studied extensively~\cite{herisse2012landing, decroon2016distance,
		ruffier2015unsteady, serra2016landing}.

	The main obstacle these works confront is the absence of vertical scale. Some
	authors estimate the height online~\cite{bergantin2021distance,
		decroon2016distance}; others cancel the dependency altogether, through neural
	networks~\cite{kooi2021inclined}, the Koopman
	operator~\cite{banday2025koopman}, or incremental nonlinear dynamic inversion
	(INDI), which identifies the control effectiveness
	online~\cite{zhou2021extended}. The control law used here is
	instead based on gain scheduling~\cite{ho2018adaptive}, which adapts the gain
	to the descent itself and has been criticized for requiring careful tuning
	against a model that is rarely available~\cite{ho2025sloped}; the tuning
	proposed here is derived from the vehicle's own properties, and so extends to a
	wide range of conditions for a given air-frame.
	
	Although land/abort decisions are not new, most methods with this capability
	rely on predicting the motion of the platform~\cite{abujoub2018landing}. That
	approach, which usually requires dedicated sensing, treats this motion as a
	predictable signal, while the present work treats it as a perturbation to be
	rejected. Here, the condition is vehicle-side: the controller's own capabilities
	are assessed without any platform prediction.
	
	This draws attention to a concept well explored in experimental psychology but less present
	in control engineering: \emph{affordance}~\cite{gibson1979ecological}, %fajen2007affordance},
	the scaling of a task's demands against the action capabilities of the actor,
	in which acting is itself a means of observing. It has already been applied to
	this maneuver: the affordance of deck-landing-ability scales the lift a
	helicopter has available against the heave of the deck it must
	reach~\cite{thomas2023deck}.
	%A recognized difficulty is that the framework
	%specifies a region of possibilities without a control law that navigates within
	%it~\cite{fajen2007affordance}.

	In the light of these concerns, BeeDeckLander is constructed as a state machine conducting the successive phases of the landing routine. Within it, a probing stage identifies the severity of the target's motion and, from the vehicle's own geometry, computational capacity and commanded acceleration, builds a feasibility condition for landing. Once this affordance-based region has been assessed BeeDeckLander decides whether to commit to the maneuver; if the decision is positive, the gains are scheduled accordingly.
	
	The contributions are threefold. First, we assemble the two gain conditions into
	a single admissible region parameterized by relative height, and make its
	non-emptiness at landing-gear height an explicit terminal feasibility condition.
	Second, we extend the sampled-data stability limit to the lateral axes under a
	non-zero commanded divergence, and show that the commanded descent rate contracts the lateral gain ceiling, so that the two axes remain coupled through
	the stability constraint even where their kinematics decouple. Third, we add a
	visual mismatch gate, a height-free check that the vehicle and the platform are synchronized.

	Section~\ref{sec:problem} states the observables, the relative dynamics and the
	assumptions. Section~\ref{sec:gains} derives the admissible gain region.
	Section~\ref{sec:impl} describes the phase machine, the probe and the commit
	decision. Section~\ref{sec:results} reports simulation results.

	%%=========================================================================
	%%  SECTION II -- PROBLEM STATEMENT
	%%  TARGET: 0.70 page
	%%
	%%  Everything here is received: notation, classical kinematics, the wind
	%%  model, the control structure. Nothing in this section is claimed.
	%%  All claims live in Section III, numbered, so a reviewer can point at them.
	%%
	%%  Symbols follow complete_math.tex. Note d_i is a DIFFERENCE, not a sum:
	%%  wind acts on the vehicle, platform motion acts on the platform, and the
	%%  visual loop observes only their relative effect.
	%%=========================================================================

	\section{PROBLEM STATEMENT}
	\label{sec:problem}
	
	The problem is the following: given the observables of a downward-looking
	camera, the vehicle's landing-gear height and its sampling interval, determine
	whether a gain exists that simultaneously preserves sampled-data stability and
	rejects the total disturbance $d_i$ at every height down to contact, and detect
	the absence of such a gain before committing to the descent.
	Section~\ref{sec:gains} answers it by constructing the two constraints and
	testing the interval between them for emptiness.
	
	\subsection{Visual observables}
	
	Let $h=z_d-z_p$ denote the relative height between the vehicle and the
	platform, with subscripts $d$ and $p$ referring to the drone and to the
	platform, and let $c=-\dot{h}$ be the closing rate. With $X=x_d-x_p$ the
	lateral relative position, the observables available to a downward-looking
	camera are
	\begin{equation}
		\label{eq:observables}
		\omega_z = -\frac{\dot{h}}{h} = \frac{c}{h},
		\quad
		x_{\mathrm{offset}} = \kappa\frac{X}{h},
		\quad
		\omega_x = \kappa\frac{\dot{x}_p-\dot{x}_d}{h},
	\end{equation}
	with $\kappa=1/\tan(\mathrm{HFOV}/2)$ converting the normalized geometric
	position $X/h$ into an image position: an intrinsic camera property, not a
	controller gain. During a descent $h$ decreases, so $c>0$, $\omega_z>0$ and the
	set-point $\omega_z^{\mathrm{set}}$ is positive. The platform is assumed planar,
	textured enough for flow estimation, and in the field of view throughout.
	
	Differentiating \eqref{eq:observables} gives the classical point-feature image
	Jacobian~\cite{longuethiggins1980interpretation}
	\begin{equation}
		\label{eq:jacobian}
		\dot{x}_{\mathrm{offset}} = -\omega_x + \omega_z\,x_{\mathrm{offset}} ,
	\end{equation}
	which separates the lateral relative motion from the apparent image
	magnification produced by the change in height. All three observables share the
	denominator $h$, which optic flow alone cannot measure.
	
	\subsection{Relative dynamics and total disturbance}
	
	The thrust command is split as $u_c=u_0+u^*$, with $u_0\approx mg$ canceling
	gravity so that the residual term commands the vehicle acceleration directly.
	Writing $u^*=mu$, still-air operation gives $a_d=u$.
	
	Because the aerodynamic force depends on airspeed rather than ground speed,
	linearizing the drag gives $\mathbf{a}_d=\mathbf{u}+\mathbf{a}_w$ with
	$\mathbf{a}_w=\lambda(\mathbf{w}-\mathbf{v}_d)$, where $\mathbf{w}$ is the wind
	velocity at the vehicle and $\lambda$ a lumped drag coefficient. Since
	$\mathbf{a}_w$ acts on the \emph{vehicle} while $a_p$ acts on the
	\emph{platform}, and the visual loop observes only their difference, we define
	the \emph{total disturbance} on each axis,
	\begin{equation}
		\label{eq:totaldist}
		d_i(t) = a_{p,i}(t) - a_{w,i}(t),
		\qquad i\in\{x,y,z\},
	\end{equation}
	so that the relative dynamics read
	\begin{equation}
		\label{eq:reldyn}
		\ddot{h} = u_z - d_z ,
		\qquad
		\dot{\omega}_x = \frac{\kappa}{h}\bigl(d_x-u_x\bigr) + \omega_z\omega_x .
	\end{equation}
	Wind is thus an additive input disturbance on the same footing as platform
	motion: substituting $d_i$ for $a_{p,i}$ leaves the plant, the sensitivity
	function and the synchronization function unchanged.
	
	\subsection{Control structure}
	
	The vertical loop regulates $\omega_z$ towards a constant positive set-point,
	producing the exponential descent of the constant-divergence
	strategy~\cite{decroon2016distance}. The lateral loop applies a PD law on the
	image offset while the platform occupies part of the field of view, and reduces
	to pure damping ($K_{P,x} \rightarrow 0$) once committed to descent:
	\begin{equation}
		\label{eq:laws}
		u_z = -K_z\bigl(\omega_z^{\mathrm{set}}-\hat{\omega}_z\bigr),
		\ 
		u_x = -K_{P,x}x_{\mathrm{offset}} + K_{D,x}\hat{\omega}_x .
	\end{equation}
	The attitude inner loop is taken to be fast relative to the visual outer loop,
	so that a commanded acceleration is realised within one visual sample. No
	integral term is used, so a steady wind appears as a bounded steady-state
	offset rather than being driven to zero, and is taken into account in
	Section~\ref{sec:impl}. Gains are scheduled against the descent rather than
	held fixed~\cite{ho2018adaptive}.
	
	\begin{assumption}\label{as:sampling}
		Each axis runs at a constant sampling interval $T_i$, into which the total
		loop dead time of that axis is absorbed. The subscript is dropped where the
		axis is clear from context.
	\end{assumption}
	
	\begin{assumption}\label{as:bounded}
		The total disturbance and the closing rate are bounded over the probe window,
		$|d_i|\leq d_{i,\max}$ and $c\leq c_{\max}$.
	\end{assumption}
	
	\begin{assumption}\label{as:sat}
		Control authority is not saturated: commanded thrust and tilt remain within the
		attainable envelope, so the realised acceleration equals the commanded one.
	\end{assumption}
	
	Assumption~\ref{as:sat} is the least benign of the three. It is violated only
	under a sustained tilt large enough that wind compensation and lateral command
	together exceed the attainable envelope.
	
	%%=========================================================================
	%%  SECTION III -- ADMISSIBLE GAIN REGION
	%%  TARGET: 1.85 pages (incl. Fig. 1 placeholder at ~0.22)
	%%
	%%  NOTATION NOTE: mu_x = kappa K_Dx T / h is the NORMALISED LATERAL GAIN,
	%%  as in complete_math.tex. The feasibility ratio uses rho to avoid the
	%%  collision. mu_x is itself the intrinsic-unit quantity of the affordance
	%%  argument: the gain expressed in units of its own ceiling.
	%%=========================================================================
	\section{ADMISSIBLE GAIN REGION}
	\label{sec:gains}
	
	Three questions must be answered before a descent can be declared feasible. Is
	the gain \emph{small enough} for the sampled loop to remain stable? Is it
	\emph{large enough} to reject the amplitude of the disturbance? And is the loop
	\emph{fast enough} to follow its frequency content? The first two bound the
	gain from above and below; the third does not, and is treated separately in
	Section~\ref{sec:chi}. The derivation is carried out for the roll/$x$ axis;
	the pitch/$y$ axis is analogous and is not repeated.
	
	\subsection{Sampled-data ceiling}
	\label{sec:ceiling}
	
	As thoroughly demonstrated in~\cite{decroon2016distance} discretising the linearised vertical model of Section~\ref{sec:problem} by
	zero-order hold gives the open loop
	\begin{equation}
		\label{eq:PD}
		P(z) = \frac{T}{h}
		\frac{\bigl(1+\tfrac{\omega_zT}{2}\bigr)z-\bigl(1-\tfrac{\omega_zT}{2}\bigr)}
		{(z-1)^2} ,
	\end{equation}
	evaluated at frozen $h$, whose closed-loop poles are the roots of
	$1+K_zP=0$. Two regimes are of interest: $K_z<h/T$, where both poles lie in $(0,1)$ and the error decays
	without sign change, and $h/T<K_z<2h/T$, where the loop remains stable but
	oscillates. The upper limit is the criterion derived by de Croon~\cite{decroon2016distance}.
	
	The lateral axis admits the same treatment, with one additional term. Applying
	zero-order hold to the second equation of \eqref{eq:reldyn} at constant height
	gives the single pole $z_x=1-\kappa K_{D,x}T/h$. During a descent at
	approximately constant divergence the height itself evolves over one sample as
	$h[k+1]=h[k]\exp(-\omega_zT)$, which yields the following.
	
	\begin{proposition}[Lateral sampled-data ceiling]
		\label{prop:ceiling}
		Under Assumption~\ref{as:sampling}, the closed-loop pole of the lateral
		damping law in \eqref{eq:laws} is
		\begin{equation}
			\label{eq:pole}
			z_x = \exp(\omega_zT)\Bigl(1-\frac{\kappa K_{D,x}T}{h}\Bigr) ,
		\end{equation}
		and $|z_x|<1$ holds if and only if the normalised gain
		$\mu_x=\kappa K_{D,x}T/h$ satisfies
		\begin{equation}
			\label{eq:mubounds}
			1-\exp(-\omega_zT) \;<\; \mu_x \;<\; 1+\exp(-\omega_zT) .
		\end{equation}
	\end{proposition}
	
	\begin{proof}
		Propagating $\omega_x$ over one sample with $h$ evolving as above multiplies
		the still-height pole by the height ratio $h[k]/h[k+1]=\exp(\omega_zT)$, giving
		\eqref{eq:pole}. Imposing $|z_x|<1$ and solving for $\mu_x$ gives
		\eqref{eq:mubounds}. The passive damping term $-\lambda\mathbf{v}_d$ of
		Section~\ref{sec:problem} contributes an additional stable pole and is
		neglected, so the bound is conservative.
	\end{proof}
	
	At zero divergence \eqref{eq:mubounds} reduces to $0<\mu_x<2$, the lateral
	counterpart of the vertical criterion. During descent, however, $\omega_z>0$
	and the admissible interval \emph{contracts symmetrically} about $\mu_x=1$, to
	a width of $2\exp(-\omega_zT)$. For $\omega_zT\ll1$ this is
	\begin{equation}
		\label{eq:latbounds}
		\frac{c}{\kappa} \;<\; K_{D,x} \;<\; \frac{2h}{\kappa T}-\frac{c}{\kappa} ,
	\end{equation}
	so the commanded descent removes lateral gain margin at both ends. The
	correction depends on the closing rate $c=h\omega_z$ which keeps the gain limit proportional to height. The two axes therefore remain coupled through the
	stability constraint even where their kinematics decouple.
	
	\begin{figure}[t]
		\includegraphics[width=\columnwidth]{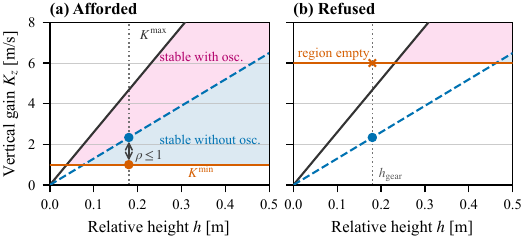}
		\caption{Graphical visualisation of the gain region. In (a), a feasible landing margin is shown, while the case of a too severe perturbation is shown in (b).}
		\label{fig:gain_region}
	\end{figure}
	
	%% Placed here for float positioning only.
	%%=========================================================================
%%  phase_machine.tex -- Fig. 2, phase machine
%%
%%  Usage:  \input{phase_machine}
%%
%%  Preamble requirements (add once to ecc27conf.tex):
%%      \usepackage{tikz}
%%      \usetikzlibrary{arrows.meta}
%%
%%  LAYOUT: two ranks. The upper rank is the nominal path, left to right,
%%  ending in DESCEND. Dropping a rank means the run ended early: ABORTED
%%  below the manoeuvre phases, REFUSED below the decision. All routing is
%%  orthogonal, all corners sharp. Boxes hold two lines (name, setpoint and
%%  gain) and each nominal transition label sits directly on its arrow, so
%%  the figure is wide and short. \pmGap sets the arrow length; it must stay
%%  longer than the widest transition label.
%%
%%  PLACEMENT: figure* floats to the TOP of a page and LaTeX pushes it
%%  forward when it does not fit. Put this \input somewhere inside
%%  Section III, not at the point in Section IV that discusses it.
%%=========================================================================
\definecolor{pmCommit}{HTML}{009E73}
\definecolor{pmCommitBg}{HTML}{E8F4EC}
\definecolor{pmRefuse}{HTML}{D55E00}
\definecolor{pmRefuseBg}{HTML}{FBEAE0}
\definecolor{pmAbortBg}{HTML}{EFEFEF}
\definecolor{pmLine}{HTML}{1A1A1A}

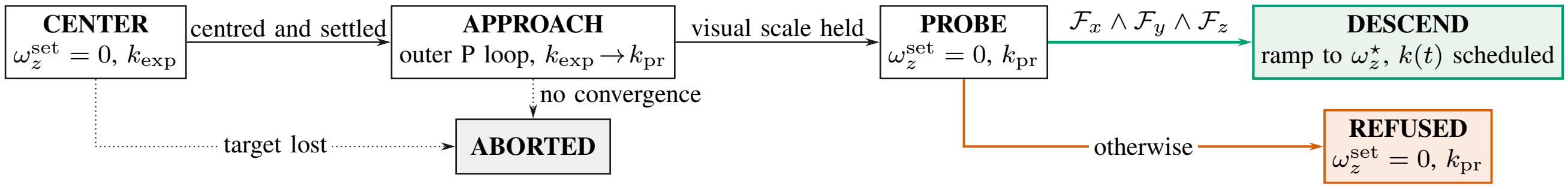
\begin{figure*}[t]
	\centering
	\def\pmGap{22.5mm}
	\def\pmDrop{-11.5mm}
	\begin{tikzpicture}[
		font=\footnotesize,
		>={Stealth[length=4.5pt,width=2.5pt]},
		box/.style     = {draw=pmLine, line width=0.5pt, fill=white,
			align=center, inner sep=2.5pt,
			minimum height=8mm, minimum width=17mm},
		commit/.style  = {box, draw=pmCommit, line width=0.8pt, fill=pmCommitBg},
		refuse/.style  = {box, draw=pmRefuse, line width=0.7pt, fill=pmRefuseBg},
		abort/.style   = {box, fill=pmAbortBg, minimum height=6mm},
		chain/.style   = {->, draw=pmLine, line width=0.5pt},
		yes/.style     = {->, draw=pmCommit, line width=0.9pt},
		no/.style      = {->, draw=pmRefuse, line width=0.7pt},
		fail/.style    = {->, draw=pmLine, line width=0.4pt, densely dotted},
		up/.style      = {font=\footnotesize, above, inner sep=1.5pt},
		on/.style      = {font=\footnotesize, fill=white, inner sep=1.5pt},
		]
		
		% ---- upper rank: the nominal path -------------------------------------
		\node[box] (C) at (0,0)
		{\textbf{CENTER}\\[0.5pt]$\omega_z^{\mathrm{set}}=0$, $k_{\mathrm{exp}}$};
		\path (C.east) ++(\pmGap,0) node[box, anchor=west] (A)
		{\textbf{APPROACH}\\[0.5pt]outer P loop, $k_{\mathrm{exp}}\!\rightarrow\!k_{\mathrm{pr}}$};
		\path (A.east) ++(\pmGap,0) node[box, anchor=west] (P)
		{\textbf{PROBE}\\[0.5pt]$\omega_z^{\mathrm{set}}=0$, $k_{\mathrm{pr}}$};
		\path (P.east) ++(\pmGap,0) node[commit, anchor=west] (D)
		{\textbf{DESCEND}\\[0.5pt]ramp to $\omega_z^{\star}$, $k(t)$ scheduled};
		
		% ---- lower rank: the run ended early ----------------------------------
		\node[abort]  (X) at (A |- 0,\pmDrop) {\textbf{ABORTED}};
		\node[refuse] (R) at (D |- 0,\pmDrop)
		{\textbf{REFUSED}\\[0.5pt]$\omega_z^{\mathrm{set}}=0$, $k_{\mathrm{pr}}$};
		
		% ---- nominal transitions, labels on the arrows -------------------------
		\draw[chain] (C) -- node[up] {centred and settled} (A);
		\draw[chain] (A) -- node[up] {visual scale held}   (P);
		\draw[yes]   (P) -- node[up] {$\mathcal{F}_x\wedge\mathcal{F}_y\wedge\mathcal{F}_z$} (D);
		
		% ---- the fork drops a rank --------------------------------------------
		\draw[no] (P.south) |- node[on,pos=0.75] {otherwise} (R.west);
		
		% ---- operational termination ------------------------------------------
		\draw[fail] (C.south) |- node[on,pos=0.75] {target lost} (X.west);
		\draw[fail] (A.south) -- node[right, inner sep=2pt] {no convergence} (X.north);
		
	\end{tikzpicture}
	\caption{\textbf{BeeDeckLander} phase machine. The upper rank is the nominal path; dropping a rank means the run ended early.}
	\label{fig:phases}
\end{figure*}
	
	\subsection{Disturbance-rejection floor}
	\label{sec:floor}
	
	The ceiling says nothing about whether the gain is large enough to reject the
	platform. For the vertical axis this question is settled
	in~\cite{herisse2012landing}, where it is proven that the gain must exceed the
	combined magnitude of the platform acceleration, the unmodeled forces and the
	ground effect, normalized by the divergence set-point. This reads
	\begin{equation}
		\label{eq:kzmin}
		K_z \;>\; K_z^{\min} \;=\; \frac{d_{z,\max}}{\omega_z^{\mathrm{set}}} ,
	\end{equation}
	with $d_{z,\max}$ absorbing all three contributions. The same work reports an
	experimental landing whose height oscillates because \eqref{eq:kzmin} could not
	be met at a $15\,\mathrm{Hz}$ outer loop: the floor exceeded a ceiling that
	would only be derived four years later~\cite{decroon2016distance}.
	
	The lateral axis is left open by that analysis, whose lateral proof assumes a
	target with no lateral dynamics and which describes the general case as an open
	problem. Indeed, with a D-only controller during the final descent,
	$\omega_x\rightarrow0$ cannot be guaranteed against a persistent disturbance, so
	the realistic objective is boundedness rather than stability: whether the
	lateral flow can be confined to an admissible region.
	
	\begin{proposition}[Lateral disturbance-rejection floor]
		\label{prop:floor}
		Under Assumption~\ref{as:bounded}, if $K_{D,x}>c_{\max}/\kappa$ then
		$|\omega_x|$ is ultimately bounded by
		$d_{x,\max}/(K_{D,x}-c_{\max}/\kappa)$. Consequently
		$|\omega_x|\leq\omega_{x,\mathrm{adm}}$ is guaranteed whenever
		\begin{equation}
			\label{eq:kmin}
			K_{D,x} \;\geq\; K_{D,x}^{\min} \;=\;
			\frac{c_{\max}}{\kappa}+\frac{d_{x,\max}}{\omega_{x,\mathrm{adm}}} .
		\end{equation}
	\end{proposition}
	
	\begin{proof}
		Substituting \eqref{eq:laws} into \eqref{eq:reldyn} gives
		$\dot{\omega}_x=-\tfrac{\kappa}{h}(K_{D,x}-c/\kappa)\omega_x+\tfrac{\kappa}{h}d_x$.
		With $V=\tfrac12\omega_x^2$,
		\begin{equation}
			\label{eq:vdot}
			\dot{V}\leq-\frac{\kappa}{h}|\omega_x|
			\Bigl[\Bigl(K_{D,x}-\frac{c_{\max}}{\kappa}\Bigr)|\omega_x|-d_{x,\max}\Bigr] ,
		\end{equation}
		which is strictly negative outside the stated ball whenever the bracket is
		positive, giving ultimate boundedness. Requiring the radius not to exceed
		$\omega_{x,\mathrm{adm}}$ yields \eqref{eq:kmin}.
	\end{proof}

    \begin{remark}[Effect of the closing rate on gain bounds]
        \label{rem:closing}
        The closing-rate correction affects both gain bounds differently.
        For the ceiling in \eqref{eq:latbounds}, its magnitude relative
        to the leading term is
        $(c/\kappa)/(2h/(\kappa T))=\omega_z^{\mathrm{set}}T/2$.
        With $\omega_z^{\mathrm{set}}=0.30\,\mathrm{s}^{-1}$ and loop
        budgets $T_z=77\,\mathrm{ms}$, $T_x=177\,\mathrm{ms}$, this amounts
        to only $1.2\%$ and $2.7\%$, respectively. The correction is
        therefore negligible, and the ceiling remains approximately
        proportional to height. For the floor in \eqref{eq:kmin},
        $c_{\max}/\kappa$ ensures positive effective damping:
        below this threshold, the range-rate coupling becomes
        destabilizing. Above it, the additional gain required is
        proportional to $d_{x,\max}/\omega_{x,\mathrm{adm}}$.
        Since $c_{\max}$ is a fixed design bound, the correction
        remains constant over the probe window, independently of height.
    \end{remark}

	\begin{remark}[Wind]
		\label{rem:wind}
		Since wind enters through $d_i$, the ceilings depend only on $h$, $T$, $\kappa$
		and $\omega_z$ and are unchanged, while the floors retain their form. Although
		$a_{p,i}$ and $a_{w,i}$ are not separable from visual data alone, the
		conditions require only their sum, so the observable quantity coincides with
		the required one.
	\end{remark}
	
	\subsection{Admissible region and terminal feasibility}
	\label{sec:region}
	
	\begin{definition}[Admissible region]
		\label{def:region}
		For each axis, the admissible gain region at relative height $h$ is
		\begin{equation}
			\label{eq:region}
			\mathcal{S}(h)=\bigl[K^{\min},\,K^{\max}(h)\bigr] ,
		\end{equation}
		with $K^{\min}$ from \eqref{eq:kzmin} on the vertical axis and
		Proposition~\ref{prop:floor} on the lateral ones, and $K^{\max}(h)$ from
		\eqref{eq:PD} and Proposition~\ref{prop:ceiling} respectively. The axis
		subscript is dropped where a statement holds for either.
	\end{definition}
	
	The ceiling is proportional to $h$ and vanishes at contact, so the two bounds
	cross at a finite height below which no admissible gain exists. Whether that
	crossing falls above or below the point of contact is decided by the only
	metric dimension the vehicle knows about itself: the height
	$h_{\mathrm{gear}}$ of its landing gear. The two cases are illustrated in Fig.~\ref{fig:gain_region}.
	
	\begin{corollary}[Terminal feasibility]
		\label{cor:feasibility}
		A descent is feasible only if $\mathcal{S}(h_{\mathrm{gear}})\neq\emptyset$,
		equivalently
		\begin{equation}
			\label{eq:rho}
			\rho \;=\; \frac{K^{\min}}{K^{\max}(h_{\mathrm{gear}})} \;\leq\; 1 .
		\end{equation}
	\end{corollary}
	
	The ratio $\rho$ is dimensionless: it expresses the gain demanded by the
	environment in units of the gain the vehicle can afford to apply, scaling a
	property of the vehicle--environment system against the corresponding
	capability of the vehicle, and $\rho\leq1$ is the condition that the landing
	remains afforded. The scheduled gain is then a trajectory within
	$\mathcal{S}(h)$, not a third bound.
	
	\subsection{Synchronization check}
	\label{sec:chi}
	
	A platform may respect the amplitude bounds while oscillating faster than the
	loop can follow. From $\omega_z=-\dot{h}/h$,
	\begin{equation}
		\label{eq:chi}
		\chi_z=\dot{\omega}_z-\omega_z^2=\frac{d_z-u_z}{h} ,
		\quad
		\chi_x=\dot{\omega}_x-\omega_z\omega_x=\frac{\kappa}{h}(d_x-u_x) .
	\end{equation}
	The vertical identity is due to~\cite{decroon2016distance} and both forms
	appear in the incremental formulations of~\cite{zhou2021extended};
	here they are used differently. Since $\chi_i/d_i$ is proportional to the closed-loop
	sensitivity function, only scaled by $1/h$, $\chi_i$ measures the fraction of the
	total disturbance that the command fails to reproduce, from $\omega_i$ and
	$\dot{\omega}_i$ alone and without any estimate of $h$. Being constructed in the
	visual space, it cannot be misled by a change in the physical origin of the
	relative motion, and so is the one test of the three that
	Remark~\ref{rem:wind} leaves entirely untouched.
	
	Writing $\chi_i^{\mathrm{probe}}=\sup_{t\in\mathcal{W}}|\chi_i(t)|$ over the
	probe window, full feasibility on axis $i$ is
	\begin{equation}
		\label{eq:feasibility}
		\mathcal{F}_i \iff
		\bigl(\mathcal{S}_i(h_{\mathrm{gear}})\neq\emptyset\bigr)
		\;\land\;
		\bigl(\chi_i^{\mathrm{probe}}\leq\chi_{i,\mathrm{adm}}\bigr) ,
	\end{equation}
	and the commit decision requires $\mathcal{F}_x\land\mathcal{F}_y\land
	\mathcal{F}_z$. The first condition asks whether the loop has authority against
	the amplitude of the disturbance; the second, whether it has bandwidth against
	its frequency content.
	
	\section{IMPLEMENTATION}
	\label{sec:impl}
	
	BeeDeckLander evaluates the conditions of Section~\ref{sec:gains} online, in a phase machine that probes before it commits. It is implemented on the vehicle, platform and downward-looking camera of Fig.~\ref{fig:setup}, simulated in Gazebo~\cite{koenig2004gazebo}.
	
	The vision front end is conventional. A colorfulness-based detector returns a
	bounding box, which becomes the region of interest for a Farneback flow field;
	a constrained affine fit over that field yields $\omega_x$, $\omega_y$ and
	$\omega_z=-\dot{h}/h$ directly, rather than the full two-dimensional divergence.
	Body rates from the inertial unit derotate the optic flow,
	as in~\cite{herisse2012landing}; this is the only non-visual measurement used,
	and it enters the measurement rather than the control law. Detection and flow
	run in a separate process from control, and every mission timer is driven by
	the camera timestamp rather than by a wall clock, so that the sampling interval
	$T_i$ of Assumption~\ref{as:sampling} is the one actually realized by the loop.
	The two intervals differ: the lateral budget pays the attitude inner loop,
	which the thrust channel does not.
	
	\subsection{Phase machine}
	\label{sec:phases}
	
	Figure~\ref{fig:phases} illustrates the phases, the commanded divergence and
	gain in each, and the visual quantity that gates the exit. The staged structure
	follows the bumblebee behaviour noted above rather than being an implementation
	convenience; piecewise-linear laws also outperform linear ones on this
	task~\cite{scheper2019evolution}.
	
	Lower-case $k$ denotes the scheduled gain, upper-case $K$ the bounds of
	Section~\ref{sec:gains}. Throughout this section $K^{\max}$ is the ceiling of
	Proposition~\ref{prop:ceiling} scaled by a safety factor $s\leq1$ absorbing
	the terms neglected in its proof. Two properties of the schedule matter for
	Section~\ref{sec:gains}. First,
	\begin{equation}
		\label{eq:schedule}
		k(t)=\mathrm{clamp}\Bigl(k_{\mathrm{exp}}
		\exp\bigl(-\!\int\!\omega_{z,\mathrm{cmd}}^{\mathrm{set}}\,dt\bigr),
		\;k_{\mathrm{floor}},\;k_{\mathrm{exp}}\Bigr) ,
	\end{equation}
	which depends only on elapsed time and the \emph{commanded} divergence, never
	on an estimate of $h$. The integrand is clamped at zero, so a retreat during
	\textsc{approach} never raises the gain back up. Second, the asymptote is
	$k_{\mathrm{floor}}=\max(K^{\min},\,\sigma K^{\max}(h_{\mathrm{gear}}))$ with
	$\sigma<1$ a contraction factor, so the descent settles just below the ceiling
	at gear height rather than using the minimal available. The probe gain is
	likewise $k_{\mathrm{pr}}=\min(k_{\mathrm{exp}},\,\sigma K^{\max}(h_{\mathrm{nf}}))$,
	where $h_{\mathrm{nf}}$ is the nominal height of the probe hold, a design
	constant of the approach schedule and not an estimate of $h$: the gain is only
	ever reduced to become admissible, never raised.
	
	\subsection{Probing and commitment}
	\label{sec:probe}
	
	Three probes run in parallel, one per axis. Each measures the \emph{residual of
		the commanded acceleration}, never a physical acceleration: the estimate is
	built from the controller's own command history, which is what makes the
	argument valid without any truth measurement reaching the controller. Writing
	$a$ for the commanded channel acceleration, each probe applies
	\begin{equation}
		\label{eq:probe}
		r=|a-\mathrm{EMA}(a)| ,
		\quad
		\hat{d}=\gamma_a\,\mathcal{P}_{95}(r)+\Delta_a ,
	\end{equation}
	followed by a leaky maximum over the window, which supplies the bound
	$d_{i,\max}$ of Assumption~\ref{as:bounded}. The de-biasing step (EMA) removes
	slow command bias and the percentile rejects isolated outliers. The two margins
	have different shapes on purpose: the multiplicative factor $\gamma_a$ inverts
	the height-dependent underestimation of the probe (attenuation of fast content),
	while the additive floor $\Delta_a$ covers unmodeled contributions.
	
	Section~\ref{sec:problem} noted that a steady wind appears as a bounded offset
	rather than being rejected. The mean removed in \eqref{eq:probe} is exactly
	that offset, and it is reused: on entry to \textsc{probe} it is promoted to a
	feed-forward term on the lateral command, on the same tick that the lateral
	proportional gain is set to zero.
	
	The mismatch probes of Section~\ref{sec:chi} run alongside, with the derivative
	history kept warm across the hand-off while the decision envelope is restarted.
	At the end of the probe window the vehicle transitions to \textsc{descend} if
	\eqref{eq:feasibility} holds on all three axes, and to \textsc{refused}
	otherwise. Each phase also carries an operational gate --- target acquisition
	in \textsc{center}, convergence of the visual scale in \textsc{approach} ---
	whose failure terminates the run as \textsc{aborted}. The distinction matters
	in Section~\ref{sec:results}: a refusal is a feasibility decision taken on a
	measured platform, an abort never reached that decision.
	
	%% Placed here for float positioning only.
	\begin{figure}[t]
		\centering
		\includegraphics[width=\columnwidth]{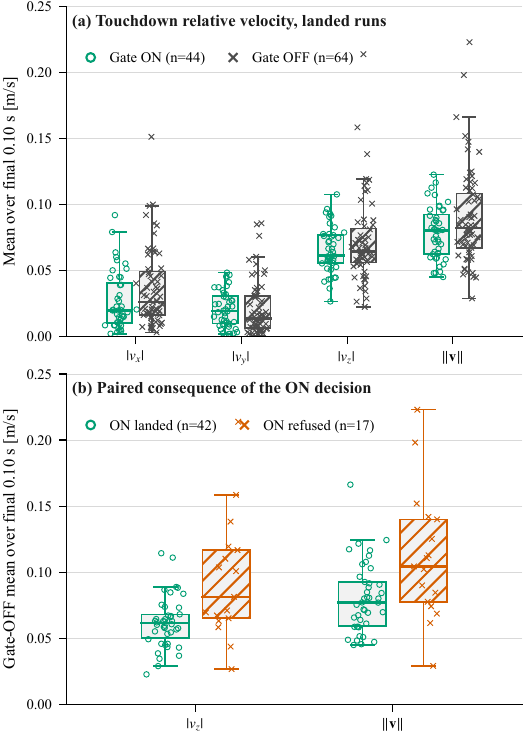}
		\caption{Results of the 144 cases validation campaign. In (a), the relative velocity and its components are shown and in (b) the gate-ON cases are paired to their gate-OFF equivalent, restricted to pairs in which the corresponding gate-OFF run reached touchdown.}
		\label{fig:validation_results}
	\end{figure}
	%%=========================================================================
	
	\section{RESULTS}\label{sec:results}
	
	An automated campaign varied wind, platform oscillation amplitude and frequency, and platform radius, and tested each condition with the feasibility gate enabled and disabled:
	$6$ (wind) $\times$ $6$ (oscillation) $\times$ $2$ (radius) $\times$ $2$ (gate states) $=144$ runs, or 72 gate-ON/gate-OFF pairs.
	
	The distinction between the two configurations is important. With the gate enabled, BeeDeckLander uses the online feasibility estimation described in Section~\ref{sec:impl} and may refuse the landing when the measured conditions are deemed infeasible. With the gate disabled the vehicle flies the same staged routine and the same gain schedule~\eqref{eq:schedule}, and the feasibility verdict is still computed and recorded, but it does not gate the descent and the schedule decays towards fixed gains instead of the probe-derived floor. The comparison is therefore between a vehicle that estimates its admissible region online and a naive vehicle that uses pre-set gains and always commits.
	
	Among the 72 gate-ON cases, 44 resulted in landing, 19 were deemed infeasible, and 9 were aborted before a feasibility decision was reached. With the gate disabled, 64 of the 72 cases resulted in landing, while 8 were aborted. Although the gate-OFF vehicle completed several landings that were refused by the gate-ON configuration, landing occurrence alone does not characterize touchdown quality. The relative touchdown velocity, averaged over the final $0.10\,\mathrm{s}$ before contact, is therefore used as the primary measure of touchdown intensity.
	
	The refusals can be attributed to the condition that produced them. Of the 19 refusals, 10 were triggered by an empty admissible region at gear height alone (Corollary~\ref{cor:feasibility}), 4 by the visual-mismatch bound of Section~\ref{sec:chi} alone, and 5 by both; no other condition was ever invoked. Refusals were attributed to the pitch axis in 12 cases, the vertical axis in 9 and the roll axis in 2, the counts overlapping where more than one axis rejected. 
	
	Since the commit requires all three axes, the governing ratio is $\rho=\max_i\rho_i$ of \eqref{eq:rho}, which separates the two populations: $0.70\pm0.13$ among accepted maneuvers against $1.08\pm0.15$ among refused ones, as median and median absolute deviation. The separation at unity is by construction for the amplitude condition, so the informative group is the four refusals decided by the mismatch bound alone: their admissible regions were non-empty on every axis, with $\rho$ between $0.61$ and $0.93$. The bandwidth test therefore rejects conditions the amplitude test admits, rather than duplicating it. Since the verdict is evaluated and recorded in gate-OFF runs as well, $\rho$ is available for every pair in Fig.~\ref{fig:validation_results}(b).

	Fig.~\ref{fig:validation_results}(a) shows the effect of the gate on this quantity: the gate-ON population exhibits a narrower distribution for each component and for the magnitude. The lateral components remain close to zero, while the expected vertical velocity at contact is
	$0.055\,\mathrm{m\,s}^{-1}$, the commanded divergence
	($0.30\,\mathrm{s}^{-1}$) times the landing-gear height
	($0.182\,\mathrm{m}$).
	
	Fig.~\ref{fig:validation_results}(b) pairs each gate-OFF outcome with the decision taken in the corresponding gate-ON run. Where the gate accepted and the vehicle landed, the gate-OFF runs exhibit relatively low touchdown velocities; where it refused, the gate-OFF distribution is broader and larger. The gate therefore acts as a pre-commitment filter: it does not guarantee that every refused case would have failed, but identifies conditions associated with more severe touchdown dynamics.
	
	%%=========================================================================
	\section{CONCLUSION}\label{sec:concl}
	
	This study proposed an affordance-based landing strategy for moving platforms using optic flow, called BeeDeckLander. Sampled-data stability and disturbance-rejection conditions were combined into an admissible gain region whose non-emptiness at landing-gear height gives a dimensionless feasibility criterion, complemented by a height-free visual-mismatch condition on synchronization with the platform's frequency content. BeeDeckLander probes before committing and then schedules its gains within the estimated region. %Over 144 simulated runs the gate refused 19 maneuvers, four on the mismatch condition alone, and the refused conditions gave larger and more dispersed touchdown velocities when flown without it. 
	The approach therefore extends previous optic-flow-based landing strategies beyond regulating a prescribed trajectory, by assessing explicitly whether the observed vehicle--environment interaction affords landing before the maneuvers are committed. Experimental validation on a drone still needs to be conducted, which will allow us to evaluate perceived noise, aerodynamic effects, actuator dynamics, and computation times. %The affordance estimate is independent of the gain-scheduled controller used here and could be combined with alternative optic-flow laws, notably incremental nonlinear dynamic inversion (INDI).
	
	% 	\section*{ACKNOWLEDGMENT}
	% 	Thanks

	% 	%%=========================================================================	
	% 	\section*{DATA AVAILABILITY STATEMENT}
	% 	The code implementation was documented throughout the whole project and is available at the \textit{GitHub} platform: \url{https://github.com/Berffe/OdometryMaxxing}

	%%=========================================================================
	%% LAST-PAGE COLUMN BALANCING
	%% IEEE asks for the two columns of the LAST page to end at the same
	%% height. Either insert a \newpage / \vfill\eject by hand at the right
	%% spot in the reference list, or load \usepackage{balance} in the
	%% preamble and put \balance just before the bibliography. Do this only
	%% at the very end, once the text is frozen.
	%%
	%% REFERENCES
	%% Two options:
	%%  (a) the manual list below -- self-contained, nothing else to compile;
	%%  (b) BibTeX:  \bibliographystyle{IEEEtran}\bibliography{mybib}
	%%      then run pdflatex, bibtex, pdflatex, pdflatex. This needs
	%%      IEEEtran.bst next to your .tex file. Whichever you choose, the
	%%      submitted PDF must contain the resolved list, never "[?]".
	%%=========================================================================
	%%  BIBLIOGRAPHY -- replaces the template's thebibliography block
	%%
	%%  IEEE numeric style: entries in ORDER OF FIRST CITATION in the text.
	%%  Recomputed from the current draft; if you add or move a \cite, the
	%%  order must be recomputed. (BibTeX with an IEEE .bst does this for you,
	%%  but a hand-written list avoids a .bst dependency at submission time.)
	%%=========================================================================

\end{document}